\documentclass[conference]{IEEEtran}
\IEEEoverridecommandlockouts
\usepackage{booktabs,graphicx}
\usepackage[hidelinks]{hyperref}
\hypersetup{pdftitle={Choosing Pseudonym Scope for Text Deduplication},pdfauthor={Chang Xu and Junyuan Tan}}
\ifdefined\XeTeXrevision
  \usepackage{fontspec}
\fi
\begin{document}
\ifdefined\XeTeXrevision\fi
\raggedbottom
\title{Choosing Pseudonym Scope for Text Deduplication}
\author{\IEEEauthorblockN{Chang Xu}
\IEEEauthorblockA{Duke University\\chang.xu@alumni.duke.edu}
\and
\IEEEauthorblockN{Junyuan Tan}
\IEEEauthorblockA{University of California, Berkeley\\junyuan\_tan@berkeley.edu}}
\IEEEaftertitletext{\footnotesize
\vspace*{-15pt}
\noindent © 2026 IEEE. Personal use of this material is permitted. Permission from IEEE must be obtained for all other uses, in any current or future media, including reprinting/republishing this material for advertising or promotional purposes, creating new collective works, for resale or redistribution to servers or lists, or reuse of any copyrighted component of this work in other works.\par
}
\maketitle
\begin{abstract}
Different pseudonyms for the same name can hide shared wording across copies of a court judgment. We test matching on 1,268 judgments and 400 constructed copies. All releases use document-specific pseudonyms. At a similarity cutoff of 0.70, original text recovered 364 copies and document-specific pseudonyms recovered 17. When copies inherited identifier annotations from their originals, shared pseudonyms recovered 364 copies and left five judgments without a retained record. Lowering the cutoff for document-specific pseudonyms restored recovery to 364. At equal recovery, original-text matching left 29 fewer judgments without a retained record (11 versus 40). Match before document-specific replacement if originals are available. With pseudonymized text alone, report judgment loss alongside copy recovery.
\end{abstract}

\section{The release decision}
An archive that combines court records from several providers may receive two versions of the same judgment. If one provider replaces a name with “Person A” and another uses “Person B,” word sequences that include the name can stop matching. A search index built from the resulting collection can return both versions of the same judgment. Yet similar wording also appears in different judgments, so making the matcher more permissive can remove records the archive needs to keep.

One approach to deduplicating large text collections compares the word sequences shared by two documents~\cite{lee}. Replacing identifying words can change this overlap even when the underlying documents are copies. An archive that controls its own release can choose which version to use for matching. An archive that receives already pseudonymized documents faces a different question. Can changing the cutoff recover copies without giving up judgment coverage?

We compare three representations for making the duplicate decision while applying the same pseudonymization rule to the text that is retained. The central comparison is at equal copy recovery. This shows what lowering the cutoff can buy when the matcher only sees text with document-specific pseudonyms, and how many judgments it costs under the retention policy. We also examine whether shared pseudonyms preserve matching when the two versions use different identifier detectors and whether the recovery gap appears with an approximate matcher on a larger set of legal records.

\section{Data and matching policy}
\subsection{Controlled copies and identifier annotations}
The Text Anonymization Benchmark (TAB) provides 1,268 English court judgments with human annotations of personal identifiers~\cite{tab}. We use the direct and quasi-identifier spans from the first annotator in sorted identifier order for each document. To obtain known copy relationships, we sample 400 different sources with a fixed seed and construct one copy per source by deleting paragraphs. For each copy, we draw a deletion probability from 5\%, 10\%, 15\%, and 20\%, and keep the opening paragraph. We carry over annotations for spans wholly contained in retained paragraphs. This gives 1,668 records, including the 400 copies. Inheriting annotations lets us vary how marked words are replaced without also changing how the copies are marked.

\subsection{The matching input and the released text}
We compare three inputs to the matcher: original text, text with shared pseudonyms, and text with document-specific pseudonyms. The two pseudonymized representations replace words in marked spans using a deterministic keyed transformation. With the same key across documents, a marked word gets the same pseudonym in both versions. With a separate key for each document, the original and copy can receive different pseudonyms for that word. In all three conditions, the archive applies document-specific pseudonyms to any record it retains. The matching input can therefore vary while the release rule stays fixed.

\begin{figure*}[!t]
\centering
\includegraphics[width=.82\textwidth]{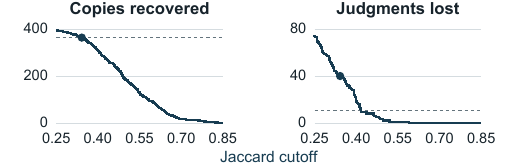}
\caption{Document-specific matching across cutoffs. Dashed lines show original-text matching at 0.70. Dots mark the highest cutoff at which document-specific matching reaches the same recovery count.}
\label{fig:cutoff}
\end{figure*}

\subsection{Finding copies and counting lost judgments}
We represent each record by a set of 32-bit hashes of consecutive five-word sequences. The Jaccard score is the number of hashes that two records share divided by the number of distinct hashes across the pair. We link records when the score reaches the cutoff, then keep the earliest record from each connected group. Original records precede the constructed copies. We use 0.70 for the fixed-cutoff comparison and then evaluate lower cutoffs for document-specific pseudonyms.

Copy recovery counts constructed copies whose linked group contains their own source. Judgment loss counts source judgments with no original or copy left. The unit is a TAB source record, with any constructed copy assigned to it. Separate source records can concern related proceedings. Our policy is to retain a record for every source judgment, so we count judgment loss alongside copy recovery.

\begin{table}[t]
\centering
\caption{Copy recovery and judgment loss with a common release rule.}
\label{tab:result}
\begin{tabular}{@{}lrrr@{}}
\toprule
Matching text & Cutoff & Copies found & Judgments lost\\
\midrule
Original & 0.70 & 364/400 & 11/1,268\\
Shared pseudonyms & 0.70 & 364/400 & 5/1,268\\
Document-specific & 0.70 & 17/400 & 0/1,268\\
Document-specific & 0.50 & 185/400 & 2/1,268\\
Document-specific & $\approx$0.34 & 364/400 & 40/1,268\\
\bottomrule
\end{tabular}
\end{table}

\section{Comparing matching cutoffs}
At a cutoff of 0.70, matching original text recovered 364 of the 400 constructed copies (Table~\ref{tab:result}). Matching with document-specific pseudonyms recovered 17, a difference of 86.75 percentage points (95\% bootstrap interval, 83.25 to 89.97 points). The interval summarizes variation in TAB across 2,000 paired resamples of connected groups formed from the links in both conditions. With document-specific pseudonyms, all source judgments still had a record and the matcher retained 383 of the constructed copies.

Matching original text also left 11 judgments unrepresented. In one of those losses, the missing judgment had a Jaccard score of 0.803 with the retained judgment, although the two concerned different court applications. The example shows why a high word-overlap score alone cannot distinguish copies from distinct records that must remain available.

Could a lower cutoff make up for the lost matches? On the same TAB collection, we explored the positive Jaccard cutoffs at which the linked groups change. At 0.50, document-specific matching recovered 185 copies and left two judgments unrepresented. It first reached the original-text recovery count of 364 at about 0.34, with the breakpoint rounding to 0.34189. At that point, 40 judgments lacked a retained record, compared with 11 using original text at 0.70. Figure~\ref{fig:cutoff} shows where the two policies reach equal recovery and Table~\ref{tab:result} gives the counts. Equal recovery here refers to the number of copies recovered. The additional 29 losses measure the cost of matching in the pseudonymized view at that recovery level on this corpus.

\section{Shared pseudonyms and a larger matching test}
\subsection{Shared pseudonyms depend on consistent markings}
With inherited markings, shared pseudonyms recovered 364 copies and left five judgments unrepresented at 0.70. Corresponding marked words receive the same replacement, so they can still contribute to overlap. Different providers may disagree about which words to replace. In a separate test, a spaCy-based detector marked the source text and an identical or different spaCy model marked the copies. At 0.70, using the same detector recovered 364 copies. Changing the detector for copies reduced recovery to 285 even though the key was shared.

\subsection{Approximate matching with MinHash}
We also tested MinHash with locality-sensitive hashing, an approximate method for finding documents with overlapping word sequences without comparing every pair~\cite{lee}. We added 1,000 constructed copies to 10,999 original records from LexGLUE's European Court of Human Rights Task A collection~\cite{lexglue} after filtering short texts and removing exact duplicates after whitespace normalization. These copies model a second source by deleting some paragraphs, adding simulated headers and footers, and introducing character edits that resemble optical character recognition errors. Identifiers were detected separately in originals and copies. We use five-word sequences and group 112 hash values into 14 bands of eight. Records that share a band bucket are linked. A copy is recovered when it joins its source's linked group.

Original-text matching recovered 965 of 1,000 copies in this setting. With document-specific pseudonyms, it recovered 56. This separate experiment checks whether the decline in copy recovery also appears with an approximate matcher. The equal-recovery cost of 29 additional judgment losses refers to the controlled TAB comparison above.

\clearpage
\section{Implications for releasing legal text}
When an archive can use original text internally and must publish document-specific pseudonyms, it can make the duplicate decision before replacing identifiers. It should still check which judgments disappear after group retention. Shared pseudonyms are another internal option when markings are consistent across versions. The detector comparison shows why agreement on which words to replace matters even if providers use the same key.

When an archive receives only pseudonymized records, a lower cutoff can recover many copies. On TAB, the 0.50 cutoff recovered more copies with two judgment losses, but reaching 364 recoveries raised the loss to 40. An archive can test a cutoff on a sample of known copies and distinct judgments. It can then compare how many copies join their sources with how many distinct judgments have a record left. This recommendation uses evidence from constructed near-duplicates with known sources. The cutoff for another collection should follow from its own duplicate examples and retention policy.

\newpage
The public repository provides the matching code and archived results for the fixed-cutoff, detector and MinHash comparisons. The figure and the reported breakpoint in Section III show the effect of lower cutoffs on the same collection.

\nopagebreak[4]
\noindent\url{https://github.com/AnthonyXu109/pseudonymization-dedup}

\section*{Acknowledgment}
OpenAI Codex and Anthropic Claude helped draft and revise the abstract and Sections I--V and write experiment and analysis code for Sections II--IV. Codex also helped plot Fig.~\ref{fig:cutoff}.

\end{document}